\documentclass{article}

 \usepackage[main, final]{neurips_2026}

\usepackage[utf8]{inputenc} 
\usepackage[T1]{fontenc}    
\usepackage{hyperref}       
\usepackage{url}            
\usepackage{booktabs}       
\usepackage{amsfonts}       
\usepackage{nicefrac}       
\usepackage{microtype}      
\usepackage{xcolor}         
\usepackage{amsmath}
\usepackage{amsthm}
\usepackage{graphicx}
\usepackage{cancel}
\usepackage{MnSymbol}
\usepackage{caption}

\newtheorem{theorem}{Theorem}
\newtheorem{lemma}{Lemma}
\newtheorem{definition}{Definition}
\newtheorem{proposition}{Proposition}
\newtheorem{corollary}{Corollary}

\usepackage{enumitem}

\usepackage{bm}

\usepackage{color-edits}
\addauthor{hh}{magenta}
\addauthor{tq}{purple}
\addauthor{bl}{blue}

\title{Compute Allocation Under\\Model-Provider Competition}

\author{%
  Tori Qiu \\
  Carnegie Mellon University \\
  \texttt{toriq@andrew.cmu.edu} \\
  \And
  Meena Jagadeesan  \\
  University of Pennsylvania \\
  \texttt{meenaj@seas.upenn.edu} \\
  \AND
  Benjamin Laufer \\
  University of Washington \\
  \texttt{blaufer@uw.edu} \\
  \And
  Hoda Heidari \\
  Carnegie Mellon University \\
   \texttt{hheidari@andrew.cmu.edu}  \\
}

\begin{document}

\maketitle

\begin{abstract}
  
Competition among LLM providers hinges not only on model accuracy, but also on latency of serving user requests, which worsens as user demand creates congestion. This creates a feedback loop between providers' compute allocation decisions, user demand, and the value of investing in inference capacity. We study this interaction through a stylized game in which two providers allocate fixed compute between training better models and reducing inference latency, while a population of users chooses between the providers based on the resulting accuracy and latency. In equilibrium, a lower-budget provider can attract users despite its compute disadvantage by exploiting congestion faced by its higher-budget competitor. This competitive pressure also reshapes how providers allocate compute. We show that relative to a symmetric baseline where providers have equal compute resources, the higher-budget provider allocates less to improving model accuracy when both providers remain viable. Finally, holding aggregate compute fixed, we characterize when an unequal distribution of compute strictly reduces equilibrium user utility. Together, our results illustrate how congestion and competition shape providers' allocation of compute between model quality and inference capacity, with  consequences for provider viability, model capabilities, and user welfare. 

\end{abstract}

\section{Introduction}

The most capable model a provider can train is not necessarily the most economical model to serve at scale, as inference costs and latency constraints under high request volumes increasingly shape the feasibility of deploying LLMs in production environments \cite{pan2025, erdil2025}. 
Providers therefore face a consequential strategic decision about how to allocate limited compute between training more capable models and quickly serving requests  when scaling commercial infrastructure~\cite{zhuang2025}.

 These compute allocation decisions resist simple solutions because they are not only shaped by user demand but simultaneously shape a provider's competitive position, creating a feedback loop between how compute is allocated and how demand is distributed. While inference-aware scaling laws argue models with high anticipated demand should be trained at smaller sizes with more data to minimize per-token costs \cite{sardana2024}, these frameworks treat inference demand as static and known at training time. In reality, competition between providers dictates inference demand: rapid adoption triggers service congestion for leading providers, drives users to more responsive competitors, and forces the providers to divert compute from model improvement to inference infrastructure.

In this work, we develop a game-theoretic model capturing how providers must anticipate the impact of their compute allocation decisions on the equilibrium volume of requests they attract.  In our model, users select the provider that maximizes capability while minimizing delay and cost, with their collective choices determining congestion for each provider. Providers, in turn, set investment profiles of accuracy and latency in anticipation of these demand responses.

\textbf{Contributions.} Our model of inference competition, in which providers jointly optimize for latency and accuracy, generalizes classical congestion routing models to settings with heterogeneous service quality (model accuracy).  We complement these theoretical results with simulations of provider dynamics using empirically grounded mappings from compute spend to response times and model accuracy. Our results reveal several important consequences of asymmetries in providers' compute budgets.

\begin{enumerate}[leftmargin=*]   
    \item A provider with a substantially lower compute budget can still attract users even with higher prices (Theorem~\ref{thm:asymmetric_viability_bound} \& Figure~\ref{fig:entry_threshold}).
    \item Compute asymmetry induces the higher-resource provider to allocate a greater fraction of its compute budget to reducing latency rather than improving accuracy (Theorem~\ref{thm:asymmetric_compute_reallocation}).
    \item Holding total compute across providers fixed, any asymmetry in its distribution strictly reduces equilibrium user welfare relative to an even split, provided both providers serve positive demand and exhaust their compute budgets (Theorem~\ref{thm:asymmetric_user_utility} \& Figure~\ref{fig:simulations_varying_delta}). 
    \item Improvements in scaling efficiency, where model capability increases more rapidly with compute, can raise the compute threshold required for an entrant to attract positive market share (Figure~\ref{fig:entry_threshold}).
\end{enumerate}

\textbf{Related work.} 
\emph{Congestion models} study investment and pricing decisions in markets where service latency increases with demand but decreases with infrastructure investment~\cite{acemoglu2007, johari2010}, with specific applications focusing on congestion and competition in platform markets~\cite{birge2025, scherrer2023}. Separately, \emph{scaling laws} characterize how pre-training loss varies with model size, data, and training compute~\cite{ghorbani2022, henighan2020, hoffmann2022,kaplan2020}. Subsequent work incorporates inference  into model training and deployment decisions,  showing that it is often economically optimal to deviate from the Chinchilla-optimal training configuration~\cite{sardana2024} and studying joint tradeoffs among accuracy, latency, and other inference costs in scaling decisions~\cite{agrawal2024, bian2025, pope2023, zhen2025,brown2024, snell2025, wu2025}. The closest work to ours studies how a single provider should route user requests across different models based on task difficulty and latency~\cite{mahmood2026routing}. 

Much of this literature considers a single provider optimizing against a fixed workload. We instead study   multiple providers whose compute allocation decisions jointly determine the distribution of user demand, connecting to prior work on how competitive incentives influence optimization objectives~\cite{immorlica2011, benporat2017, benporat2019, ginart2021} and can lead AI providers to diverge from maximizing model accuracy  or user utility~\cite{jagadeesan2023, jagadeesan2024, dean2024}. 
\section{Model}\label{sec:model}
Our model focuses on two key performance dimensions in LLM deployment decisions. \emph{Accuracy} quantifies a  model's task-specific capability, typically measured through benchmark performance, and is defined  in our model as the negation of pre-training loss for consistency with prior work~\cite{hoffmann2022}. \emph{Latency}  measures the delay between a query and response, expressed in \texttt{sec/token/user}, and  depends on deployment choices including model size, number of machines, and routing policies.

\subsection{Problem Setup}

We consider a setting with two inference API providers, indexed as $i \in \{1,2\}$, each with a fixed compute budget $C_i$. A continuum of users generates a total demand of $M > 0$ requests per second. Provider  $i$ additionally charges a fixed per-request price $p_i$, which we assume is exogenous to characterize provider strategies over the full price space. We model competition to attract users as a two-stage game. In the first stage, providers simultaneously allocate their compute budgets between model training and inference.   In the second stage, users observe the resulting accuracy, latency, and price and allocate their requests between the two providers accordingly.

\textbf{Provider decision.} Each provider decides how to allocate compute between inference (reducing latency) and training (improving model accuracy). Let $c_{\ell,i}, c_{\alpha,i} \in \mathbb{R}_{+}$ denote provider $i$'s compute investments in inference and training, respectively. Units of $c_{\ell,i}$ correspond to the provider's spend on serving infrastructure or techniques that accelerate inference~\cite{leviathan2023, dao2022}, while units of $c_{\alpha,i}$ represent R\&D spend dedicated to training more capable models. Provider $i$'s compute budget defines the  strategy set  $S_i := \{ (c_{\ell,i},c_{\alpha,i})\in\mathbb R_+^2: c_{\ell,i}+c_{\alpha,i}=C_i \}$. For the remainder of the paper, we write $s_i := (c_{\ell,i},c_{\alpha,i}) \in S_i$ for provider $i$'s strategy and $s:=(s_1,s_2)\in S_1 \times S_2$ for the \emph{joint} provider strategy profile. 

To translate these compute allocations into model performance, we define an accuracy function $A: \mathbb{R}_{+} \to \mathbb{R}$ and latency function $L: [0, M] \times \mathbb{R}_{+} \to \mathbb{R}_{+}$.  For provider $i$, $A(c_{\alpha,i})$ is the  accuracy achieved with $c_{\alpha,i}$ units of compute, while $L ( r_i,  c_{\ell, i})$ is the latency experienced by users when serving request volume $r_i$ with $c_{\ell, i}$ units of inference compute.\footnote{In Appendix \ref{appx:subsec:latency_and_accuracy_dependencies}, we consider a variant where $L$ depends on both compute allocations.}

\textbf{User utilities.} For provider strategy $s_i = (c_{\ell, i}, c_{\alpha, i})$ and request load $r_i$, the utility per unit of user mass from choosing provider $i$ is
\begin{equation}\label{eq:user_utility}
     f_i(s_i; r_i) := A(c_{\alpha,i}) - \lambda L ( r_i,  c_{\ell, i}) - p_i,  
    \end{equation}

where $\lambda > 0$ scales the user's sensitivity to latency relative to model accuracy.

\subsection{User Request Split}

Fix a provider strategy profile $s=(s_1,s_2)$ and let $\mathcal {R} := \{(r_1,r_2)\in\mathbb R_+^2:
r_1+r_2=M \}$ denote the set of feasible request allocations. 
We characterize the equilibrium request split of the user subgame induced by $s$.

\begin{definition}[Congestion-balanced user equilibrium] \label{def:indif_condition}
Fix provider allocations $s = (s_1, s_2)$. A feasible request split $(r_1, r_2)$ with $r_1 + r_2 = M$ is a \emph{congestion-balanced user equilibrium} if no user can increase their utility by switching providers. When both providers receive positive demand, user utility is equalized such that  $A(c_{\alpha, 1}) - \lambda L (r_1,  c_{\ell, 1}) - p_1 = A(c_{\alpha, 2}) - \lambda L (M - r_1, c_{\ell, 2}) - p_2$. When only one provider receives positive demand, its user utility must be at least as high as that offered by the other provider at zero demand.
\end{definition}
 
This equilibrium corresponds to the Wardrop equilibrium of a congestion game, where no user can increase utility by switching routes, but generalized to incorporate heterogeneous accuracy levels alongside latency costs. A Wardrop equilibrium can be viewed as an instance of a \textit{pure-strategy} Nash equilibrium in a game with a continuum of players  \cite{correa2011}. 

\begin{lemma}[Uniqueness of user equilibrium]\label{lemma:uniqueness_of_user_equilibrium}
Suppose $L(r_i, c_{\ell, i})$ is continuous and strictly increasing in $r_i$. Then, for every provider allocation $(s_1, s_2) \in S_1 \times S_2$, there exists a unique  congestion-balanced user equilibrium.
\end{lemma}

The proof of Lemma \ref{lemma:uniqueness_of_user_equilibrium} is presented in Appendix \ref{appx:subsec:uniqueness_of_user_equilibrium}. Because users are a  continuum of infinitesimal players, any aggregate equilibrium request split can be implemented through a pure assignment of users to providers. Strictly increasing latency costs ensure that this aggregate equilibrium request allocation is unique, so allowing individual users to adopt mixed strategies does not change the equilibrium request split \cite{correa2011}. 

Lemma~\ref{lemma:uniqueness_of_user_equilibrium} therefore defines a user-equilibrium mapping 
$r^*: S_1 \times S_2 \to\mathcal{R}$ for $r^* (s) := (r_1^*(s),r_2^*(s))$, where $r_i^*(s)$ denotes the  equilibrium request volume received by provider $i$ under strategy profile $s = (s_1, s_2)$. In particular, $r_1^*(s_1, s_2) +  r_2^*(s_1, s_2) = M$. Because prices are fixed exogenous parameters, we suppress the dependence of $r^*(s_1, s_2)$ on fixed prices $p_1,p_2$ throughout.

Throughout, $r_i$ denotes a generic request load, whereas $r_i^*(s)$ denotes provider $i$'s request volume at the unique user equilibrium induced by provider strategy profile $s$. Similarly, $s_i$ denotes a generic provider strategy, and $s^* = (s_1^*, s_2^*)$ a PNE of the provider game. Thus, $r^*(s^*)$ is the request allocation realized at a provider equilibrium. We write $r_i^*(s_i, s_{-i})$ and $r_i^*(s)$ interchangeably and suppress the strategy-profile argument when it is clear from context. 

\subsection{Mapping Compute to Performance} \label{subsec:compute-to-performance}
We assume $A$ and $L$ are continuous and differentiable  with respect to their inputs, and a provider serving zero requests incurs zero latency, i.e., $L(0, \; \cdot \;) = 0$. We combine pre-training and test-time compute into a single accuracy budget, abstracting away from the stage at which compute is used to improve model capabilities. This isolates the tradeoff between accuracy and serving capacity without explicitly modeling the additional latency from test-time scaling.

To formalize the relationship between compute spend and model performance, we enforce three minimal assumptions which reflect well-documented empirical regularities in ML systems.

\begin{enumerate}[leftmargin=*]
    \item \emph{$A$ is nondecreasing in $c_{\alpha,i}$.} Investing in more pre-training FLOPs, higher-quality data curation, or larger parameter counts yields a more capable model across modalities \cite{kaplan2020, hoffmann2022, henighan2020}.
    \item  \emph{$A$ is strictly concave in $c_{\alpha,i}$.} This captures diminishing returns to training compute, consistent with empirical scaling laws showing progressively smaller performance improvements from additional compute~\cite{hoffmann2022, kaplan2020, ghorbani2022, muennighoff2023, henighan2020}. Together, assumptions (1) and (2) imply that $A$ is strictly increasing in $c_{\alpha, i}$.
    \item \emph{$L$ is strictly increasing in $r_i$, strictly decreasing in $c_{\ell, i}$ for $r_i > 0$, and jointly convex in $(r_i, c_{\ell, i})$.} Latency increases with request volume and decreases with inference compute~\cite{pope2023, agrawal2024}. Joint convexity implies that unevenly distributing request load and inference compute across providers cannot reduce average latency relative to an even allocation, which is consistent with queueing-theoretic results on expected response time being jointly convex in request arrivals and processing capacity~\cite{harel1987}.
\end{enumerate}

These assumptions allow us to characterize competition across a broad class of performance functions, independent of specific hardware architectures, while our simulations instantiate $A$ and $L$ using empirically motivated   scaling functions.

\subsection{Provider Equilibrium}

\textbf{Provider utilities.} Provider $i$'s  utility is given by revenue minus compute expenditure
\begin{equation}\label{eq:provider_utility}
g_i(s_i, s_{-i}) := p_i  \; r_i^*(s_i, s_{-i}) - c_{\ell, i} - c_{\alpha, i}.
    \end{equation}

A strategy profile $s^* = (s_1^*, s_2^*)$ is a \emph{pure-strategy Nash equilibrium} (PNE) of the provider game if, for every provider $i$ and all $s_i \in S_i$, $g_i(s_i^*, s_{-i}^*) \ge g_i(s_i, s_{-i}^*)$.    Under the assumptions above, the provider game admits a  PNE. The proof of Theorem \ref{thm:provider_pne_existence} is provided in Appendix \ref{appx:subsec:provider_pne_existence}.

\begin{theorem}[PNE existence for provider allocations]\label{thm:provider_pne_existence}
Consider the provider game with strategy sets $S_i = \{ (c_{\ell, i}, c_{\alpha, i}) \in \mathbb{R}_{+}^2 : c_{\ell, i} + c_{\alpha, i} = C_i \}$  and payoffs $g_i (s) = p_i \, r_i^*(s) - c_{\ell, i} - c_{\alpha, i}$, where $p_i > 0$ and  where $r_i^*(s)$ is the unique user equilibrium induced by allocations $s$. Then the provider game admits a pure-strategy Nash equilibrium. 
\end{theorem}

\begin{proof}[Proof sketch of Theorem \ref{thm:provider_pne_existence}]
Since each provider exhausts its compute budget $C_i$, maximizing $g_i$ is equivalent to maximizing equilibrium market share $r_i^*$.  Fixing the rival's compute allocation $s_{-i}$, Provider $i$ attracts at least $\bar r_i\in(0,M]$ requests if and only if its utility at that load is at least the rival's utility at load $M-\bar r_i$. By concavity of $A$ and convexity of $L$, this utility difference is concave in Provider $i$'s compute allocation, so the set of allocations attracting at least $\bar r_i$ requests is convex. We use this to show provider payoffs are quasiconcave in their own allocation. Since the strategy sets are nonempty, compact, and convex, and payoffs are continuous, Kakutani's fixed-point theorem guarantees a PNE.
\end{proof}

\section{Main Theoretical Results} \label{sec:theory_results}

Equipped with this setup, we can examine the effects of compute asymmetries for any accuracy and latency functions which satisfy the properties in Section \ref{subsec:compute-to-performance}. Throughout this section, we fix $M>0$, and $p_1,p_2>0$. We begin with a \emph{symmetric baseline}  where both providers have identical compute budgets ($C_1 = C_2 = C$) and charge equal prices ($p_1 = p_2 = p$). 

We then consider two different \emph{asymmetric} comparisons with this baseline to distill the effects of compute asymmetry. In Section~\ref{subsec:compute_allocation},  we hold the higher-budget provider's compute budget fixed while reducing its competitor's budget in the asymmetric case to study how competition affects compute allocation.  In Section~\ref{subsec:user_utility}, we instead hold aggregate compute fixed and redistribute it between providers in the asymmetric case to isolate the effect of the \emph{distribution} of compute  on user welfare. 

\subsection{Market Share Split}\label{subsec:market_share_split}

We first establish the equilibrium market-share split in the symmetric baseline, which serves as the reference outcome for our comparisons after introducing compute asymmetry.

\begin{proposition}[Equal market split for baseline]
 Suppose $C_1 = C_2 = C$ and $p_1 = p_2 = p > 0$. Then the baseline admits a symmetric PNE in which  both providers choose identical allocation strategies $(c_{\ell, 1}^*, c_{\alpha, 1}^*)= (c_{\ell, 2}^*, c_{\alpha, 2}^*)$ and serve the same number of requests $r_1^*(s^*)=r_2^*(s^*)=M/2$.
\label{prop:baseline_equal_split}
\end{proposition}

\begin{proof}[Proof sketch of Proposition \ref{prop:baseline_equal_split}] The full proof is presented in Appendix \ref{appx:sec:symmetric_baseline}. When providers have identical budgets and prices, exchanging their compute allocations reverses their equilibrium request shares. We exploit this symmetry to construct an equivalent zero-sum game in which any provider PNE corresponds to a saddle point. We then show that any such saddle point induces a symmetric saddle point, establishing the existence of a symmetric PNE whenever a PNE exists. At this symmetric equilibrium, identical compute allocations and prices imply that both providers serve $M/2$ requests.
\end{proof}

Let $c_{\ell}^{\mathrm{sym}}$ and $c_{\alpha}^{\mathrm{sym}}$ denote each provider's optimal allocations in a symmetric PNE, as defined above, and consider asymmetric compute budgets $C_1 > C_2$. Using this setup, we characterize the minimum compute budget required for the lower-budget provider to attract positive market share and prevent an incumbent provider from capturing full market share.

\begin{theorem}[Compute threshold for market viability]\label{thm:asymmetric_viability_bound}Assume $0 < C_2 < C_1$ and  let 
\begin{align*}
   U_1^*(M, C_1, p_1) = \max_{\substack{c_\ell, c_\alpha \ge 0\\c_{\ell} + c_{\alpha} = C_1}} \bigl[A(c_{\alpha}) - \lambda L(M,\, c_{\ell}) - p_1 \bigr] 
\end{align*}
denote the maximum utility that Provider 1 can offer a user when serving all $M$ requests. Define
\begin{align*}
\overline C_2 &= \inf\left\{c\geq 0: A(c)-p_2>U_1^*(M,C_1,p_1)\right\},
\end{align*}
where $\inf\emptyset=+\infty$. The following statements are equivalent. 
\begin{enumerate}[label=(\roman*)]
    \item $C_2>\overline C_2$.
    \item At every PNE $(s_1^*,s_2^*)$, Provider 2 receives positive demand, i.e., $r_2^*(s_1^*,s_2^*)>0$.
    \item There exists a PNE $(s_1^*,s_2^*)$ where Provider 2 receives positive demand, i.e., $r_2^*(s_1^*,s_2^*)>0$.
\end{enumerate}
Moreover, $\overline{C_2}$ is non-increasing in $M$ and strictly decreasing wherever it is positive and finite. If $(c_{\ell,1}^m,c_{\alpha,1}^m)$ maximizes $U_1^*$, then
$(p_2-p_1) < \lambda L(M,c_{\ell,1}^m)$ implies $\overline{C}_2<C_1$.
\end{theorem}

\begin{proof}[Proof sketch of Theorem \ref{thm:asymmetric_viability_bound}]
The full proof is presented in Appendix \ref{appx:subsec:asymmetric_viability_bound}.
Since providers exhaust their compute budgets, maximizing profit is equivalent to maximizing equilibrium market share.
Suppose Provider 1 serves the entire market ($r_1=M$). Its maximum achievable user utility is $U_1^*$, while Provider 2 can offer utility $A(C_2)-p_2$ at zero load by allocating its entire budget to accuracy. If $C_2>\overline C_2$, then $A(C_2)-p_2>U_1^*$, so Provider 2 can attract positive demand regardless of Provider 1's allocation. Thus, any PNE with $r_2^*=0$ admits a profitable
deviation by Provider 2.
Conversely, if $C_2\leq\overline C_2$, Provider 1 can choose an allocation attaining $U_1^*$, which sustains $r_1=M$ regardless of Provider 2's allocation. Thus, any PNE with $r_1^*<M$ admits a profitable deviation by Provider 1. Since both deviations increase market share without changing
compute expenditure, the threshold exactly characterizes
whether Provider 2 receives positive demand at every PNE.
\end{proof}


\paragraph{Congestion and market entry.}
Theorem~\ref{thm:asymmetric_viability_bound} establishes a threshold for the lower-budget provider that is independent of equilibrium selection and shows that Provider 2 attracts positive demand either at every PNE or at none. The threshold $\overline{C_2}$ is shaped by the entrant's ability to offer competitive latency and prices against an incumbent serving the entire market. A price advantage ($p_1>p_2$) lowers this threshold, while a larger market size $M$ increases the incumbent's congestion and makes entry easier.

\subsection{Compute Allocation}\label{subsec:compute_allocation}
With this characterization of the entry threshold, we can now examine how compute asymmetry affects providers' equilibrium compute allocations when both providers are viable. Specifically, we compare a symmetric baseline with budgets $(C_1,C_1)$ to an asymmetric game with budgets $(C_1,C_2)$, where $C_1>C_2$. Holding Provider 1's budget fixed across the two settings isolates the effect of changing competitive conditions on its compute allocation.

\begin{theorem}[Incumbent compute allocation under asymmetric competition]
\label{thm:asymmetric_compute_reallocation}
Fix $C_2 < C_1$, and $p_1 = p_2 = p$.  Suppose $L$ is twice continuously differentiable and satisfies $\frac{\partial^2 L}{\partial {r} \partial c_{\ell}}(r,c_{\ell}) < 0$ for all $r > 0$.  Let $(c_\ell^{\mathrm{sym}},c_\alpha^{\mathrm{sym}})$ denote an allocation at a symmetric PNE of the baseline with budgets $(C_1, C_1)$, and let $s^* = (s_1^*, s_2^*)$  be any PNE of the asymmetric game with budgets $(C_1, C_2)$, where $s_i^* = (c_{\ell, i}^*, c_{\alpha, i}^*)$.

If the equilibrium request split satisfies $r_i^*(s^*) > 0$ for every provider $i$, then 
\begin{align*}
c_{\ell,1}^*\geq c_\ell^{\mathrm{sym}} \qquad \text{ and } \qquad c_{\alpha,1}^*\leq c_\alpha^{\mathrm{sym}}.
\end{align*}
Both inequalities above are strict if Provider 1's inference- and accuracy-compute allocations are strictly positive in both equilibria, i.e., $c_{\ell}^{\mathrm{sym}}, c_{\ell, 1}^* > 0$ and $c_{\alpha}^{\mathrm{sym}}, c_{\alpha, 1}^* > 0$.
\end{theorem}

\begin{proof}[Proof sketch of Theorem~\ref{thm:asymmetric_compute_reallocation}]
 The full proof is presented in Appendix~\ref{appx:subsec:asymmetric_allocation_distortion}. At any PNE where both providers receive positive demand, each provider's equilibrium compute allocation $(c_{\ell, i}^*, c_{\alpha, i}^*)$ maximizes its user utility at its request load; otherwise, it could reallocate compute to attract additional users and increase profit. With $p_1 = p_2$ and $C_1 > C_2$, Provider 1 must serve more than half of the market at any PNE, attracting more than $M/2$ requests.
Thus, Provider 1's allocations in the symmetric and asymmetric equilibria solve the fixed-budget problem from Lemma~\ref{lemma:asymmetric_distortion} at request loads $M/2$ and $r_1^* > M/2$, respectively. Since Provider 1's compute budget  $C_1$ is unchanged across both settings, Lemma~\ref{lemma:asymmetric_distortion} implies $c_{\ell,1}^*\geq c_\ell^{\mathrm{sym}}$ and $c_{\alpha,1}^*\leq c_\alpha^{\mathrm{sym}}$.
\end{proof}

Both providers receive positive demand at every PNE whenever $C_2 > \overline{C}_2$ (Theorem~\ref{thm:asymmetric_viability_bound}), so this allocation comparison applies whenever the lower-budget provider remains viable. 

\textbf{Compute reallocation driven by congestion.} At a fixed total compute expenditure, greater request load increases the marginal value of inference compute relative to training compute, shifting the optimal allocation toward reducing latency (Lemma~\ref{lemma:asymmetric_distortion}). Theorem~\ref{thm:asymmetric_compute_reallocation} translates this mechanism into a competitive equilibrium. Specifically, when the lower-budget provider remains viable, the higher-budget provider serves more than half the market and allocates more compute to inference and less to accuracy relative to the symmetric baseline. Even when both providers share identical compute-to-performance mappings, a provider's compute advantage need not translate into greater model capability, as serving a larger user base can divert compute toward routine inference provisioning.


The higher-budget provider's reallocation toward inference does not necessarily increase monotonically with compute asymmetry. Once the higher-budget provider captures the entire market, its incentive to invest in inference capacity to attract additional users vanishes as it cannot increase revenue by attracting additional users. The positive demand condition underlying Theorem~\ref{thm:asymmetric_compute_reallocation} no longer holds, meaning its equilibrium allocation need not maximize user utility at its request load  $M$.


\subsection{User Utility}\label{subsec:user_utility}

The preceding results show how compute asymmetry affects both the distribution of user demand and providers' compute allocation decisions. A natural follow-up is whether the competitive pressure for providers to shift their compute allocation generates positive spillovers for users. 


To isolate the consequences of compute \emph{distribution} from those of aggregate capacity, we hold the total compute fixed at $2C_{\mathrm{avg}}$, where $C_{\mathrm{avg}}$ denotes the average compute budget per provider, and compare asymmetric equilibria with a symmetric baseline. In the symmetric baseline, each provider's budget is $C_{\mathrm{avg}}$, while under asymmetry, Provider 1 has budget $C_1 = C_{\mathrm{avg}} + \delta$ and Provider 2 has budget $C_2 = C_{\mathrm{avg}} - \delta$, where $0 < \delta < C_{\mathrm{avg}}$. Since all users receive the same utility at the user equilibrium (Definition~\ref{def:indif_condition}), we let $f(s)$ denote the equilibrium user utility induced by the providers' compute allocations $s$. Throughout, our equilibrium comparisons are conditional on the existence of the relevant PNE, which Theorem~\ref{thm:provider_pne_existence} guarantees.

\begin{theorem}[User utility with asymmetric compute]\label{thm:asymmetric_user_utility}
Fix $p_1 = p_2 = p > 0$ and an average compute budget  $C_{\mathrm{avg}} > 0$. Suppose that $L$ additionally satisfies $L\left(\frac{r+r'}{2},\frac{c_\ell+c_\ell'}{2}\right) <
\frac{L(r,c_\ell)+L(r',c_\ell')}{2}$
for any distinct $(r,c_\ell)$ and $(r',c_\ell')$ with
$r,r'>0$ and $L(r,c_\ell)=L(r',c_\ell')$.

Let $s_{\mathrm{sym}}^* = (s_{1, \mathrm{sym}}^*, s_{2, \mathrm{sym}}^*)$ denote a symmetric PNE  allocation for the baseline with budgets  $(C_{\mathrm{avg}},  C_{\mathrm{avg}})$, where $s_{1, \mathrm{sym}}^* = s_{2, \mathrm{sym}}^* = (c_{\ell}^\mathrm{sym}, c_{\alpha}^\mathrm{sym})$. 
For any $0 < \delta < C_{\mathrm{avg}}$, let $s_{\delta}^* = (s_{1, \delta}^*, s_{2, \delta}^*)$ be a PNE of the asymmetric setting with budgets $C_1=C_{\mathrm{avg}}+\delta$ and $C_2=C_{\mathrm{avg}}-\delta$. If both providers receive positive demand at this equilibrium, then it holds that: 
\begin{align*}
f(s_\delta^*) < f(s_{\mathrm{sym}}^*).
\end{align*}
\end{theorem}

\begin{proof}[Proof sketch of Theorem \ref{thm:asymmetric_user_utility}] The full proof is presented in Appendix \ref{appx:subsec:user_utility_degradation}. We first show that a symmetric PNE maximizes user utility at request load $M/2$ over all feasible allocations under budget $C_{\mathrm{avg}}$.  Otherwise, a provider could reallocate its compute
to offer higher utility at load $M/2$.

At an asymmetric equilibrium where both providers
receive positive demand, user utilities are equal. By Jensen's inequality, strict concavity of $A$ and joint convexity of $L$ bound this common utility by the utility attainable at the averaged compute allocation and equal request load $M/2$. Since the averaged allocation is feasible under budget $C_{\mathrm{avg}}$, it cannot outperform the symmetric baseline. 

The inequality is strict whenever the providers' accuracy investments differ. Otherwise, equal user utility implies equal latency, and the additional condition on $L$ makes the inequality strict because the providers have unequal budgets. Thus, the asymmetric equilibrium yields strictly lower user utility. By Theorem~\ref{thm:asymmetric_viability_bound}, this comparison
applies to every PNE whenever the lower-budget provider is above the viability threshold.
\end{proof}


\textbf{Compute distribution versus aggregate capacity.} Theorem~\ref{thm:asymmetric_user_utility} shows that when both providers receive positive requests, an asymmetric distribution of a fixed aggregate compute budget strictly reduces equilibrium user utility.  Even when the dominant provider offers a more accurate model, its greater model capability does not compensate for the loss of compute resources for its competitor.  This welfare loss arises even though each provider optimally allocates its budget in response to its equilibrium request load.

\textbf{Monotonicity of user welfare loss.}  Theorem~\ref{thm:asymmetric_user_utility} establishes that any positive compute asymmetry strictly reduces equilibrium user utility relative to the symmetric baseline, under the stated assumptions, but it does not establish whether this loss increases monotonically with the degree of asymmetry. This distinction matters for interventions that seek to reduce compute concentration. If non-monotonic, partial reductions may not improve welfare, even though restoring equal compute budgets yields strictly higher utility.


\section{Simulations with Empirically Grounded Functions}\label{sec:simulations}

The theoretical results analytically characterize the equilibria for accuracy and latency functions that satisfy the assumptions of Section~\ref{subsec:compute-to-performance}, under the requirement providers exhaust their compute budgets. We complement this analysis with numerical simulations using empirically motivated quadratic latency (in request load) and power-law accuracy functions, where providers may leave compute unspent.

\subsection{Setup}
\textbf{Latency curve.}  LLM inference consists of prefill and decode phases, which have distinct memory, compute, and latency tradeoffs. Our model abstracts these phases into a composite measure of time-to-first-token (prefill) and inter-token latency (decode).  Motivated by the relationship observed between serving load and latency 
(Appendix~\ref{appx:latency_functional_form}), as well as latency measurements for production-derived request traces and workloads on open-source models ranging from 7B to 175B~\cite{wu2026fastserve, goel2026}, we use the stylized quadratic function
\begin{equation}\label{eq:latency_func}
    L(r_i, c_{\ell, i}) = \frac{r_i^2}{(1 + c_{\ell, i})^b},
\end{equation}

for $b > 0$.  This function is meant to be a tractable approximation of how latency varies with request load and inference compute in practice, not a universal latency scaling law.

 \textbf{Compute-to-accuracy curve.} We assume test loss decays as a power law in training compute, consistent with empirical scaling laws for pre-training~\cite{ghorbani2022}. Defining accuracy as a constant minus loss gives
\begin{equation}\label{eq:accuracy_func}
A(c_{\alpha, i}) = 1 - ( c_{\alpha, i})^{-q},
\end{equation}
for a  scaling exponent $q > 0$, with empirical estimates ranging from $0.05$ to $0.15$.~\cite{kaplan2020, hoffmann2022, porian2024}\footnote{Hoffmann et al.~\cite{hoffmann2022} do not directly report a compute-scaling exponent, but their fitted loss function $L(N,D)=E+AN^{-0.34}+BD^{-0.28}$, combined with the approximation $C\propto ND$, implies $q=\frac{0.34(0.28)}{0.34 + 0.28}\approx 0.154$.} For numerical evaluation, we  restrict $c_{\alpha, i} > 0$. $A(c_{\alpha, i})$ remains well-defined for positive training compute but decreases without bound as $c_{\alpha, i} \to 0^+$ under this specification, though accuracy could be normalized to a finite range to guarantee boundedness.

\textbf{Simulation details.} Each simulation compares two equilibria. The full-budget benchmark (dashed lines) corresponds to the theoretical setting in which providers exhaust their compute budgets, while the simulated equilibria (solid lines and markers) allow providers to leave compute unspent, subject to $c_{\ell,i}+c_{\alpha,i}\leq C_i$. To compute the simulated equilibria, we identify candidate request splits using bisection and compute the providers’ profit-maximizing allocations directly. We retain splits at which users are indifferent between providers and accept a candidate only if a search over each provider's feasible allocation set finds no profitable deviation, up to a numerical tolerance  of $10^{-3}$.  Parameter settings for which no verified pure-strategy equilibrium is found are omitted from the figures.  


\subsection{Simulation Results}\label{subsec:simulation_results}

Full simulation results are in Appendix~\ref{appx:simulations}.  Unless otherwise stated, we set $\lambda=0.001$, $b=1.0$, $q=0.1$, $p_1=p_2=40$ and use compute budget $C=5000$ for the baseline.  As before,  $\delta$ denotes the degree of compute asymmetry and $c_\ell^{\text{sym}}$ denotes inference compute at the symmetric equilibrium.  We use $f_{\text{sym}}$ and $f_\delta$  as shorthand for the equilibrium user utility with budgets $(C_{\mathrm{avg}}, C_{\mathrm{avg}})$ and $(C_{\mathrm{avg}} + \delta, C_{\mathrm{avg}} - \delta)$, respectively.

\begin{figure}[!ht]  
    \centering
    \includegraphics[width=\linewidth]{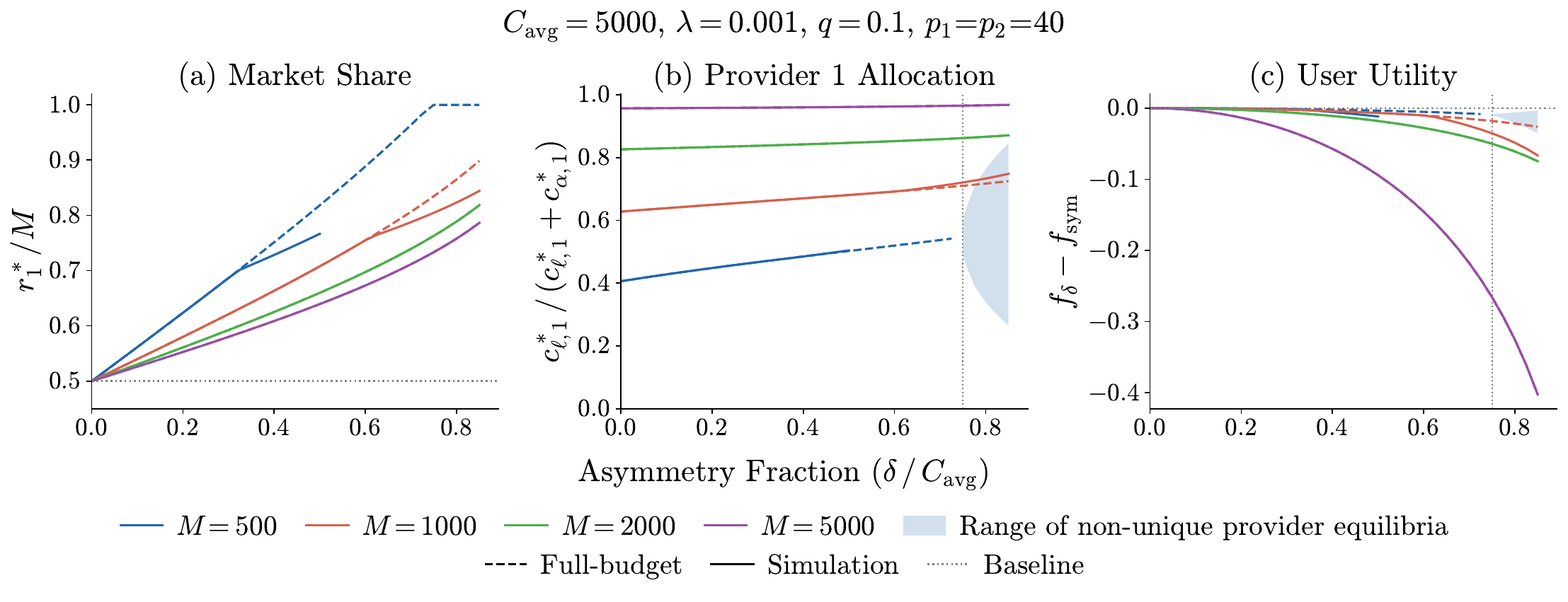}
    \caption{\textbf{Equilibrium effects of compute asymmetry under fixed aggregate compute.} Provider budgets are $(C+\delta,C-\delta)$ with $C=5000$. (a) Provider~1's market share increases with asymmetry, but its lower-budget competitor retains positive demand. (b) Provider~1 allocates an increasing fraction of its expenditure to inference. (c) Compute asymmetry reduces user utility relative to the symmetric baseline, except where slack budgets leave equilibrium outcomes unchanged. Solid lines show simulated equilibria; dashed lines show the full-budget theoretical benchmark.} 
    \label{fig:simulations_varying_delta}  
\end{figure}

\textbf{Compute asymmetry effects.} Figure~\ref{fig:simulations_varying_delta} holds aggregate compute $C_1 + C_2$ fixed, with budgets $C_1=C+\delta$ and $C_2=C-\delta$. Consistent with Theorem~\ref{thm:asymmetric_viability_bound}, the lower-budget provider remains viable even under substantial compute asymmetry.  At $\delta/C=0.85$, Provider~1 has over $12 \times$ Provider~2's budget, yet its lower-budget competitor continues to attract users across the simulated market sizes.  Provider~1 generally devotes an increasing fraction of its expenditure to inference as asymmetry grows. Meanwhile, equilibrium user utility declines with compute asymmetry relative to the symmetric baseline, although the magnitude of this loss varies with  $M$ and is more pronounced where greater congestion makes additional inference investment more valuable. As a result, simulated outcomes approach the full-budget theoretical benchmark as market size increases, coinciding with it at $M=5000$. 

\begin{figure}[!ht]
    \centering
    \includegraphics[width=\textwidth]{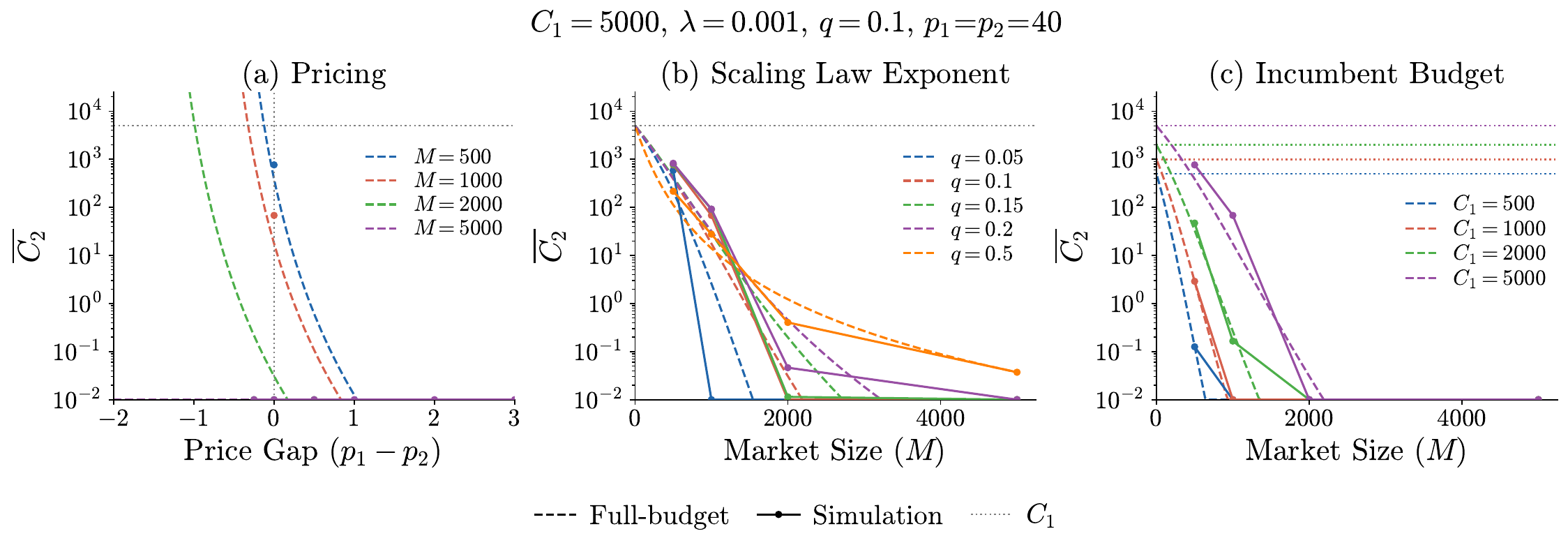}
    \caption{\textbf{Parameters affecting the compute threshold for entry.}  (a) Price undercutting lowers the threshold. (b) Steeper scaling (higher accuracy-scaling exponent $q$) lowers the threshold in small markets and raises it in large ones. (c)  Greater incumbent compute increases the threshold. Dashed lines show the theoretical prediction, while solid markers show simulated equilibria where a PNE was found.}
    \label{fig:entry_threshold}
\end{figure}

\textbf{Scaling progress as an entry barrier.}  We next hold Provider~1's budget fixed and examine the minimum compute budget $\overline{C}_2$ required for Provider~2 to attract positive demand (Figure~\ref{fig:entry_threshold}), as characterized by Theorem~\ref{thm:asymmetric_viability_bound}. Paradoxically, improvements in accuracy scaling can \emph{raise} barriers to entry. Increasing the effective scaling exponent $q$ lowers the threshold in smaller markets but raises it in larger ones. Although more efficient scaling allows entrants to achieve higher accuracy with less compute, it can also amplify the incumbent's compute advantage. In larger markets, this advantage can outweigh the entrant's lower congestion, allowing the incumbent to retain more demand despite its higher serving load. Thus, improvements in scaling efficiency can raise entry barriers by disproportionately benefiting compute-rich providers. 


\begin{figure}[!ht]
\centering 
\includegraphics[width=\textwidth]{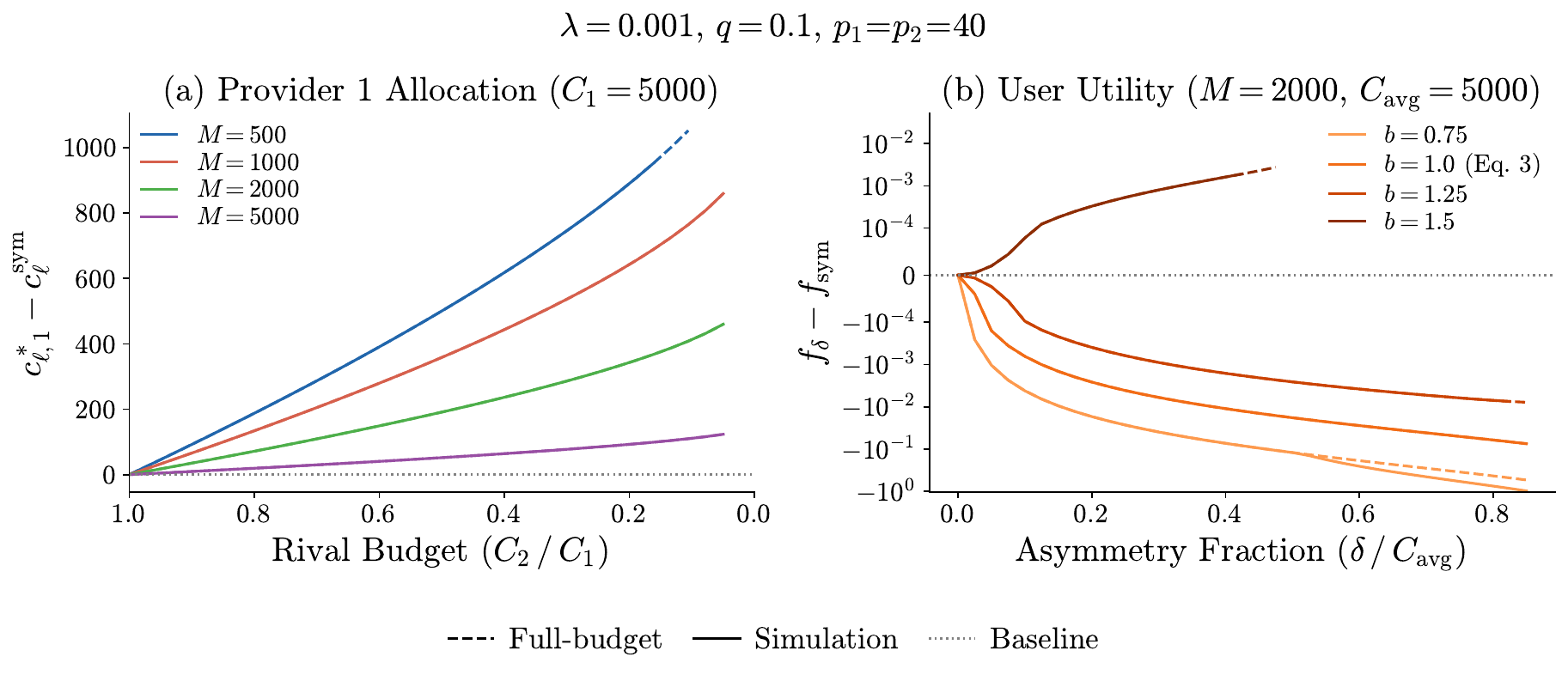}
\caption{\textbf{Sensitivity of the theoretical results to model assumptions.} (a) Provider~1's inference-compute allocation relative to the symmetric $(C_1,C_1)$ baseline. Note that the reversed horizontal axis means asymmetry increases and the rival budget decreases from left to right. 
 (b) Equilibrium user utility relative to the symmetric baseline for $L(r_i,c_{\ell,i})=r_i^2/(1+c_{\ell,i})^b$, which is jointly convex if and only if $b \le 1$. 
The vertical axis uses a symmetric-log scale, linear within $\pm 10^{-4}$. Lines end where Provider~1 serves all $M$ requests.}
\label{fig:assumption_limits}
\end{figure}

\paragraph{Allocation shifts depend on budget exhaustion.} 

Figure~\ref{fig:assumption_limits}(a) revisits Theorem~\ref{thm:asymmetric_compute_reallocation} by holding Provider~1's budget fixed while reducing its rival's budget.
For larger markets ($M\geq 2000$), simulations agree with the predicted shift toward inference. Across all simulated market sizes, Provider~1 increases its absolute inference investment relative to the symmetric baseline as the rival's budget decreases, though the magnitude of this increase is larger in small markets, where Provider~1's additional inference investment is more substantial. Importantly, the simulations show that the predicted reallocation toward inference persists even when providers can leave compute unspent, although the theoretical result is derived under the assumption that providers exhaust their budgets.

\paragraph{Welfare losses depend on latency curvature.} Figure~\ref{fig:assumption_limits}(b) tests the joint convexity assumption underlying Theorem~\ref{thm:asymmetric_user_utility} by varying $b$ in Equation~\eqref{eq:latency_func},
where larger values of $b$ make inference compute more effective at reducing latency. Recall that joint convexity holds for $b\leq 1$. The simulations show that compute asymmetry reduces equilibrium user utility  even up to $b=1.25$, extending the welfare result beyond the theoretical guarantee. However, at $b=1.5$, the welfare effect reverses, and equilibrium user utility increases with compute asymmetry relative to the symmetric baseline. This reversal suggests that concentrating inference compute at the higher-demand provider  can reduce its congestion costs enough to offset the loss from reducing the lower-budget provider's resources for improving accuracy and reducing latency.

\section{Conclusion}

This paper studies how competition shapes the allocation of compute between model training and inference serving among LLM providers, revealing several counterintuitive consequences of asymmetric compute budgets. First, a lower-budget provider can attract positive demand despite its compute disadvantage. However, improvements in accuracy scaling may disproportionately benefit compute-rich providers and raise barriers to entry, potentially offsetting this congestion advantage. Second, we establish conditions under which an asymmetric distribution of a fixed aggregate compute budget strictly reduces equilibrium user utility relative to an even distribution, even when the higher-budget provider offers a more accurate model.  Together, these findings suggest that advances in model capabilities do not necessarily translate into equivalent gains  for users, as  the benefits of improved accuracy depend on how compute resources are distributed and allocated under competition.

\textbf{Limitations.}
We assume that providers independently invest compute in improving model accuracy, omitting supply-side spillovers from open-weight models, distillation, and cross-provider model routing~\cite{olmedo2026}. Such mechanisms may allow lower-budget providers to benefit from models developed using competitors' compute, potentially dampening the effects of compute concentration. We also assume that providers share common, publicly known accuracy and latency functions, abstracting away from competitive advantages arising from differences in model architectures, hardware, and compute efficiency.

\begin{ack}
We thank Tim Dettmers for helpful and inspiring discussions during the early stages of this project.
\end{ack}

\bibliography{refs}
\bibliographystyle{plain}

\newpage
\appendix

\section{Proofs for Symmetric Baseline}\label{appx:sec:symmetric_baseline}

\subsection{Properties of User Equilibrium}
\begin{lemma}[Continuity and symmetry of user equilibrium]\label{lemma:user_equilibrium}
For any provider choices $(c_{\ell,1}, c_{\alpha,1})$ and $(c_{\ell,2}, c_{\alpha,2})$ with $c_{\ell,i} + c_{\alpha,i} =  C_i$ and prices $p_1, p_2$, there exists a unique user equilibrium split $(r_1^*, r_2^*)$ with $r_1^* + r_2^* = M$. Moreover:
\begin{enumerate}
    \item[(a)] If $A(c_{\alpha,1}) - p_1 = A(c_{\alpha,2}) - p_2$ and $c_{\ell,1} = c_{\ell,2}$, then $r_1^* = r_2^* = M/2$.
    \item[(b)] The equilibrium split $r_1^*$ is continuous in the provider choices.
\end{enumerate}
\end{lemma}

\begin{proof}[Proof of Lemma \ref{lemma:user_equilibrium}]
 Existence and uniqueness of the user equilibrium follow
from Lemma~\ref{lemma:uniqueness_of_user_equilibrium}. For part (a), suppose $A(c_{\alpha,1}) - p_1 = A(c_{\alpha,2}) - p_2$ and $c_{\ell,1} = c_{\ell,2} = c_\ell$. The indifference condition reduces to $L(r_1, c_\ell) = L(M - r_1, c_\ell)$. Since $L$ is strictly increasing in its first argument, this equality holds if and only if $r_1 = M - r_1$. Thus, the unique user equilibrium satisfies $r_1^* = M/2$. 

For part (b), let $s_i=(c_{\ell,i},c_{\alpha,i})$
denote Provider $i$'s allocation, and define $\Delta(r_1; s_1, s_2) = A(c_{\alpha,1})-\lambda L(r_1,c_{\ell,1})-p_1 -
\bigl[ A(c_{\alpha,2}) - \lambda L(M-r_1,c_{\ell,2})-p_2 \bigr]$. Define the potential function $\Phi(r_1; s_1, s_2) = \int_0^{r_1} \Delta (x; s_1, s_2) \, dx$. Since $\Delta$ is jointly continuous in the request allocation and provider strategies and strictly decreasing in $r_1$, $\Phi$ is continuous in $(r_1, s_1, s_2)$ and strictly concave in $r_1$. The congestion-balanced user equilibrium is precisely $r_1^*(s_1, s_2) = \arg \max_{r_1 \in [0, M]} \Phi(r_1; s_1, s_2)$. An interior maximizer satisfies $\Delta(r_1)=0$. At the boundaries, $r_1=0$ is a maximizer if and only if $\Delta(0) \le 0$, while $r_1=M$ is a maximizer if and only if $\Delta(M) \ge 0$. These conditions coincide with the user equilibrium conditions when only Provider 2 or Provider 1, respectively, receives positive demand. Because $[0,M]$ is compact and $\Phi$ is continuous, Berge's maximum theorem implies that the maximizer correspondence is upper hemicontinuous. Since $\Phi$ is strictly concave in $r_1$, the maximizer is unique. Therefore, $r_1^* (s_1,s_2)$ is continuous in the provider allocations.
\end{proof}

\subsection{Existence of Symmetric Provider Equilibrium}

\begin{proof}[Proof of Proposition \ref{prop:baseline_equal_split}]
    Let $S := \{(c_{\ell}, c_{\alpha}) \in \mathbb{R}_+^2: c_\ell + c_\alpha = C \}$ denote the feasible strategy set common to both providers, and write $s_i=(c_{\ell,i},c_{\alpha,i})$. Since providers have identical performance functions and prices, symmetry and uniqueness of the user equilibrium imply $r_1^*(s_1, s_2) + r_1^* (s_2, s_1) = M$.

    Define $ H(s_1, s_2) := p \, r_1^* (s_1, s_2) $. Since both providers exhaust their budgets, their payoffs satisfy $g_1(s_1,s_2)=H(s_1,s_2)-C$ and $g_2(s_1,s_2)=pM-H(s_1,s_2)-C$. Thus, a PNE of the provider game is precisely a saddle point of $H$, with Provider 1 maximizing $H$ and Provider 2 minimizing it. Moreover, $H(s_1, s_2) + H(s_2, s_1) = p M$, so $H(s,s) = p \, (M/2)$ for every $s \in S$.

    By Theorem~\ref{thm:provider_pne_existence}, a PNE $(s_1^*,s_2^*)$ exists. The saddle-point inequalities give $H(s,s_2^*)\le H(s_1^*,s_2^*) \le H(s_1^*,s)$ for all $s \in S$. Taking $s=s_2^*$ in the first inequality and $s=s_1^*$ in the second yields $\frac{p M}{2} \le H(s_1^*, s_2^*) \le \frac{p M}{2}$, so $H(s_1^*,s_2^*)=p\, (M/2)$.

    It follows that for every $s \in S$, $H(s,s_2^*)\le\frac{pM}{2} =H(s_2^*,s_2^*)$. By symmetry, $H(s_2^*,s)=pM-H(s,s_2^*)\ge\frac{pM}{2}$. Therefore, $(s_2^*, s_2^*)$ is also a saddle point of $H$, and hence a symmetric PNE. Since both providers choose identical allocations at the same price, the unique user equilibrium satisfies $r_1^*=r_2^*=\frac{M}{2}$.
    \end{proof}

\section{Proofs for General Performance Functions}
\label{appx:sec:general_performance_proofs}
This section presents proofs of the main theoretical results for accuracy and latency functions satisfying the assumptions in Section~\ref{subsec:compute-to-performance}, allowing for arbitrary provider compute budgets and prices rather than restricting attention to the symmetric baseline.


\subsection{Existence and Uniqueness of User Equilibrium}\label{appx:subsec:uniqueness_of_user_equilibrium}
\begin{proof}[Proof of Lemma \ref{lemma:uniqueness_of_user_equilibrium}]
Define the \emph{net user utility difference} function
\begin{align*}
\Delta f (r_1) = \bigl[A(c_{\alpha,1}) - \lambda\, L(r_1,\, c_{\ell,1}) - p_1\bigr] \;-\; \bigl[A(c_{\alpha,2}) - \lambda\, L(M - r_1,\, c_{\ell,2}) - p_2\bigr].
\end{align*}

Since $L$ is continuous and strictly increasing in requests,  $\Delta f$ is continuous and  strictly decreasing in $r_1$ on $[0, M]$. We consider three cases.
\begin{enumerate}[leftmargin=*]
    \item If $\Delta f(0) \le 0$, then the allocation  $(r_1^*,r_2^*)=(0,M)$ is a user equilibrium. Provider 2 offers at least as much utility as Provider 1 would offer at zero load. Since  $\Delta f$ is strictly  decreasing, no allocation with $r_1>0$ can be an  equilibrium.
    \item If $\Delta f(M) \ge 0$, then the allocation $(r_1^*,r_2^*)=(M,0)$ is a user equilibrium. Provider 1 offers at least as much utility as Provider 2 would offer at zero load. Strict monotonicity of $\Delta f$ rules out any other equilibrium. 
    \item Otherwise,  $\Delta f(0)>0$ and $\Delta f(M)<0$. By continuity and the intermediate value theorem, there exists $r_1^*\in(0,M)$ such that  $\Delta f(r_1^*)=0$. This allocation is a user   equilibrium because both providers offer equal utility.  Since $\Delta f$ is strictly decreasing, this root is unique.
\end{enumerate}

Thus, in every case, there exists a unique equilibrium $(r_1^*, r_2^*)$ satisfying $r_1^*+r_2^*=M$.
\end{proof}

\subsection{Existence of Provider Equilibrium}\label{appx:subsec:provider_pne_existence}


\begin{theorem}[Berge's maximum theorem]
Let $X$ be a topological space and $S \subset \mathbb{R}^n$ be nonempty and compact. Suppose $f:S\times X\to\mathbb{R}$
is continuous. Define the value function $v(x):=\max_{s\in S}f(s,x)$ and the maximizer correspondence $B(x):=\arg\max_{s\in S}f(s,x)$. 
Then $v$ is continuous, and $B$ is nonempty, compact-valued, and upper hemicontinuous. 
\label{thm:berges_maximum}
\end{theorem}

\begin{corollary}[PNE via convex best responses]\label{corollary:pne_br}
Let each $S_i \subset \mathbb{R}^{n_i}$ be nonempty, compact, and convex, and each payoff function $g_i$ continuous on  $\prod_{j=1}^N S_j$. If for every $s_{-i} \in \prod_{j \neq i} S_j$, the set $\arg\max_{s_i \in S_i} g_i(s_i, s_{-i})$ is convex, then the game has a PNE. 
\end{corollary}

\begin{proof}[Proof of Corollary~\ref{corollary:pne_br}]
By continuity of $g_i$ and compactness of $S_i$, each provider's best-response correspondence is nonempty and compact-valued. It is also upper hemicontinuous by Theorem~\ref{thm:berges_maximum}. Since best responses are convex-valued by assumption, the joint best-response correspondence satisfies the conditions of Kakutani's fixed-point theorem. Hence, a PNE exists.
\end{proof}

\begin{proof}[Proof of Theorem~\ref{thm:provider_pne_existence}] 
Each provider $i$ chooses $(c_{\ell, i}, c_{\alpha, i}) \in S_i := \{(c_{\ell, i}, c_{\alpha, i}) \in \mathbb{R}_{+}^2: c_{\ell, i} + c_{\alpha, i} = C_i \}$, with payoff $g_i(s_i, s_{-i}) = p_i  r_i^* - C_i$, where $s_i=(c_{\ell,i},c_{\alpha,i})$. Since each provider exhausts its compute budget, we can parameterize its strategy by its inference allocation $c_{\ell,i} \in [0,C_i]$, with $c_{\alpha,i}=C_i-c_{\ell,i}$. Thus, each strategy set $S_i$ is a nonempty, convex, and compact line segment in $\mathbb{R}_+^2$. 

By Lemma~\ref{lemma:user_equilibrium}, the equilibrium request split $r_i^*(s_i,s_{-i})$ is continuous in the joint provider strategy profile,  so $g_i$ is also continuous. We show that $g_i(s_i, s_{-i})$ is quasiconcave in $s_i$ for every fixed rival allocation $s_{-i}$.   Since $p_i>0$ and $C_i$ is fixed, it suffices to show that $r_i^*$ is quasiconcave in $s_i$. 

Fix the rival's allocation $s_{-i}$ and consider any request load $\bar{r}_i \in (0,M]$. Define the user-utility difference at this load as
\begin{align*}
    \Delta_i(\bar r_i;s_i,s_{-i}) &:= A(c_{\alpha,i})
    -\lambda L(\bar r_i,c_{\ell,i})-p_i -\bigl[ A(c_{\alpha,-i})  - \lambda L(M-\bar r_i,c_{\ell,-i}) - p_{-i}\bigr].
\end{align*}

Since $L$ is strictly increasing in request load, $\Delta_i$ is strictly decreasing in $\bar{r}_i$.
By the user equilibrium conditions, Provider $i$ receives at least $\bar r_i$ requests if and only if
its utility at load $\bar r_i$ is at least the rival's utility at load $M-\bar r_i$. Thus,
$r_i^*(s_i,s_{-i})\geq\bar r_i \iff \Delta_i(\bar r_i;s_i,s_{-i}) \ge 0$. 

For fixed $\bar r_i$ and $s_{-i}$, $\Delta_i$ is concave in $s_i$, since $A(c_{\alpha,i})$ is concave in accuracy compute,
and $-\lambda L(\bar r_i,c_{\ell,i})$ is concave in inference compute. Therefore, the upper contour set
$\{s_i\in S_i: r_i^*(s_i,s_{-i})\geq\bar r_i\} = \{s_i\in S_i: \Delta_i(\bar r_i;s_i,s_{-i})\geq 0\}$ is convex. The upper contour sets for $\bar r_i\leq 0$ and $\bar r_i>M$ are $S_i$ and the empty set, respectively, and are also convex. Since every upper contour set of $r_i^*$ is convex, $r_i^*$ is quasiconcave in $s_i$. Because $p_i > 0$ and $C_i$ is fixed, $g_i = p_i r_i^* - C_i$ is also quasiconcave, implying that each provider's best-response correspondence is convex-valued. Since the strategy sets are nonempty, compact, and convex, and the payoffs are continuous, Corollary~\ref{corollary:pne_br} guarantees existence of a PNE.
\end{proof}

\subsection{Compute Threshold for Market Viability} \label{appx:subsec:asymmetric_viability_bound}

This section proves Theorem~\ref{thm:asymmetric_viability_bound}, which establishes a compute threshold above which a provider can attract positive demand regardless of how its competitor allocates its compute budget.

\begin{proof}[Proof of Theorem~\ref{thm:asymmetric_viability_bound}]
By Theorem~\ref{thm:provider_pne_existence}, the provider game admits a PNE. Suppose Provider 1 serves the entire market, so that $r_1 = M$ and $r_2 = 0$. By definition, the maximum utility Provider 1 can offer at the load $r_1 = M$ is
\begin{align*}
   U_1^*(M, C_1, p_1) = \max_{\substack{c_\ell, c_\alpha \ge 0\\c_{\ell} +  c_{\alpha} = C_1}}
   \bigl[A(c_{\alpha}) - \lambda L(M,\, c_{\ell}) - p_1 \bigr].
\end{align*}

Since $L(0, c_{\ell, 2}) = 0$ and $A$ is strictly increasing,  the maximum user utility Provider 2 can offer at zero load is $A(C_2) - p_2$, attained by allocating its full budget to accuracy. We consider two cases. 

\begin{itemize}[leftmargin=*]
    \item[] \textbf{Case 1.} If  $C_2>\overline C_2$, then $A(C_2)-p_2>U_1^*(M,C_1,p_1)$.  By allocating its entire budget to accuracy, Provider 2 offers strictly higher utility at zero load than Provider 1 can offer at load $M$, regardless of Provider 1's allocation. Thus, the unique user equilibrium must assign positive demand to Provider 2. Suppose for contradiction that a PNE $(s_1^*,s_2^*)$ satisfies $r_2^*(s_1^*,s_2^*)=0$. Provider 2 could deviate to $(c_{\ell,2},c_{\alpha,2}) =(0,C_2)$ and attract positive demand. Since its total expenditure remains $C_2$ and $p_2>0$, this deviation strictly increases its payoff, contradicting the PNE. Hence, $r_2^*(s_1^*,s_2^*)>0$ at every PNE. Moreover, there exists a PNE by Theorem \ref{thm:provider_pne_existence}, which must satisfy $r_2^*(s_1^*,s_2^*)>0$. 
    \item[] \textbf{Case 2.} If $C_2\leq\overline C_2$, then $ A(C_2)-p_2\leq U_1^*(M,C_1,p_1)$. Let $(c_{\ell,1}^m,c_{\alpha,1}^m)$ attain $U_1^*$. Under this allocation, Provider 1 offers at least as much utility at load $M$ as Provider 2 can offer at zero load, regardless of Provider 2's allocation. Thus, $r_1=M$ is the unique user equilibrium by Lemma~\ref{lemma:user_equilibrium}.
    Suppose, for contradiction, that a PNE $(s_1^*,s_2^*)$ satisfies $r_1^*(s_1^*,s_2^*)<M$. Provider 1 could deviate to $(c_{\ell,1}^m,c_{\alpha,1}^m)$ and capture the entire market. Since its total expenditure remains $C_1$ and $p_1>0$, this deviation strictly increases its payoff, contradicting the PNE.  Thus, $r_1^*(s_1^*,s_2^*)=M$ at every PNE. 
\end{itemize}

Together, the two cases above establish that Provider 2 receives positive demand at every PNE if and only if $C_2>\overline{C}_2$. Since Theorem~\ref{thm:provider_pne_existence} guarantees at least one PNE exists and Case 2 rules out positive demand at any PNE when $C_2\leq\overline{C}_2$, this is also equivalent to the existence of a PNE where Provider 2 receives positive demand. Thus,  (i), (ii), and (iii) are equivalent.

\textbf{Monotonicity of the threshold.} Fix $M' > M$ and let $(c_{\ell,1}^{m'},c_{\alpha,1}^{m'})$ maximize  $U_1^*(M', C_1, p_1)$. Since $L$ is strictly increasing in request load,
\begin{align*}
    U_1^*(M',C_1,p_1) &=A(c_{\alpha,1}^{m'}) -\lambda L(M',c_{\ell,1}^{m'})-p_1\\
    &<A(c_{\alpha,1}^{m'}) -\lambda L(M,c_{\ell,1}^{m'})-p_1\\
    &\leq U_1^*(M,C_1,p_1). 
\end{align*}
Therefore, $U_1^*$ is strictly decreasing in $M$. Since $A$ is continuous and strictly increasing, $\overline{C}_2$ is non-increasing in $M$ and strictly decreasing wherever the threshold is positive and finite. 

\textbf{Comparison with incumbent budget.}  Let $(c_{\ell, 1}^m, c_{\alpha, 1}^m)$ maximize $U_1^*(M, C_1, p_1)$. By definition, 
\begin{align*}
    U_1^*(M,C_1,p_1)+p_2 &= A(c_{\alpha,1}^m)
    -\lambda L(M,c_{\ell,1}^m) +(p_2-p_1).
\end{align*}

Thus, if $(p_2 - p_1) < \lambda L(M, c_{\ell, 1}^m)$, then $U_1^*(M, C_1, p_1) + p_2 < A(c_{\alpha, 1}^m) \le A(C_1)$. By continuity and monotonicity of $A$, there exists $c<C_1$ such that $A(c)-p_2>U_1^*$. Therefore, $\overline C_2<C_1$.
\end{proof}

\subsection{Congestion and Compute Reallocation}\label{appx:subsec:asymmetric_allocation_distortion}

This section proves Lemma~\ref{lemma:asymmetric_distortion}, which establishes how a provider's optimal allocation of a fixed compute expenditure changes with request load, and Theorem~\ref{thm:asymmetric_compute_reallocation}, which applies this result to provider competition under asymmetric compute budgets.

\begin{lemma}[Higher request load shifts compute allocation]\label{lemma:asymmetric_distortion}
Fix a provider $i$ with compute budget $C_i > 0$. For any request load $\rho \ge 0$, define 
$c_{\ell, i}^{\mathrm{opt}}(\rho) := \arg\max_{0\leq c_{\ell, i} \leq C_i} \{ A(C_i - c_{\ell, i})-\lambda L(\rho,c_{\ell, i}) \}$, with $c_{\alpha, i}^{\mathrm{opt}}(\rho)=C_i-c_{\ell, i}^{\mathrm{opt}}(\rho)$. 

Suppose  $L$ is twice continuously differentiable and satisfies $\frac{\partial^2 L}{\partial {r} \partial c_{\ell}}(r,c_{\ell}) < 0$ for $r > 0$. Then, for any $\rho'> \rho \ge  0$, $c_{\ell, i}^{\mathrm{opt}}(\rho') \ge  c_{\ell, i}^{\mathrm{opt}}(\rho)$ and $c_{\alpha, i}^{\mathrm{opt}}(\rho')\leq c_{\alpha, i}^{\mathrm{opt}}(\rho)$.  Both inequalities are strict whenever the optimal inference and accuracy allocations are strictly positive at both request loads. 
\end{lemma}

\begin{proof}[Proof of Lemma~\ref{lemma:asymmetric_distortion}]
Fix a provider $i$ and compute budget $C_i > 0$. Since $c_{\alpha, i} = C_i - c_{\ell, i}$, the user utility in Equation~\eqref{eq:user_utility}, evaluated at fixed request load $\rho$ and total expenditure $C_i$, can be written as $\phi_i(c_{\ell, i}; \rho) := A(C_i-c_{\ell,i})-\lambda L(\rho,c_{\ell,i}) - p_i$.  By strict concavity of $A$ and convexity of $L$ in inference compute, $\phi_i$ is strictly concave in $c_{\ell,i}$. Hence, the optimal allocation $c_{\ell,i}^{\mathrm{opt}}(\rho)$ exists and is unique.

Since $L$ is twice continuously differentiable, for any $\rho'>\rho\geq 0$ and
$c_{\ell,i}'>c_{\ell,i}$, 
\begin{align*}
\phi_i(c_{\ell,i}';\rho') -\phi_i(c_{\ell,i};\rho') - \bigl[
\phi_i(c_{\ell,i}';\rho) -\phi_i(c_{\ell,i};\rho)
\bigr] &=-\lambda
\int_{\rho}^{\rho'}
\int_{c_{\ell,i}}^{c_{\ell,i}'}
\frac{\partial^2 L}{\partial r\partial c_\ell}
(r,c_\ell)\,dc_\ell\,dr
>0.
\end{align*}
 
Therefore, greater request load strictly increases the relative benefit of inference compute. 

Suppose for contradiction that $c_{\ell,i}^{\mathrm{opt}}(\rho') <  c_{\ell,i}^{\mathrm{opt}}(\rho)$. By optimality at load $\rho$, 
\begin{align*}
\phi_i(c_{\ell,i}^{\mathrm{opt}}(\rho);\rho) -f _i(c_{\ell,i}^{\mathrm{opt}}(\rho');\rho) \geq 0.
\end{align*}

Strict increasing differences then imply 
\begin{align*}
\phi_i(c_{\ell,i}^{\mathrm{opt}}(\rho);\rho') -
\phi_i(c_{\ell,i}^{\mathrm{opt}}(\rho');\rho') &>
\phi_i(c_{\ell,i}^{\mathrm{opt}}(\rho);\rho) - \phi_i(c_{\ell,i}^{\mathrm{opt}}(\rho');\rho) \geq 0,
\end{align*}
contradicting the optimality of $c_{\ell, i}^{\mathrm{opt}}(\rho')$ at  $\rho'$. Therefore, $c_{\ell,i}^{\mathrm{opt}}(\rho') \ge c_{\ell,i}^{\mathrm{opt}}(\rho)$. Since total compute is fixed at $C_i$, the corresponding accuracy is non-increasing and $c_{\alpha,i}^{\mathrm{opt}}(\rho') \le c_{\alpha,i}^{\mathrm{opt}}(\rho)$. 

Finally, suppose both optimal allocations for accuracy and latency are strictly positive at both $\rho$ and $\rho'$. If the optimal inference allocations were equal, the first-order conditions would imply $\frac{\partial L}{\partial c_\ell}
(\rho',c_{\ell,i}^{\mathrm{opt}}(\rho)) = \frac{\partial L}{\partial c_\ell}(\rho,c_{\ell,i}^{\mathrm{opt}}(\rho))$. However, this contradicts the strictly negative
cross-partial of $L$ for $\rho'>\rho$. Thus, the inference allocation strictly increases, and the accuracy allocation strictly decreases.
\end{proof}

\begin{proof}[Proof of Theorem~\ref{thm:asymmetric_compute_reallocation}]
We first show that at a provider equilibrium where both providers receive positive demand, each provider's equilibrium compute allocation maximizes user utility at the realized request load.  Fix such a PNE $(s_1^*,s_2^*)$ and a provider $i$. By Definition~\ref{def:indif_condition},
\begin{align*}
A(c_{\alpha,i}^*) -\lambda L(r_i^*,c_{\ell,i}^*)-p_i  =  A(c_{\alpha,-i}^*)
-\lambda L(M-r_i^*,c_{\ell,-i}^*)-p_{-i}.
\end{align*}

 Suppose Provider $i$'s allocation does not maximize user utility at request load $r_i^*$ subject to its budget $C_i$. Then, there exists a feasible alternative $(\widetilde{c}_{\ell,i},\widetilde{c}_{\alpha,i})$ satisfying $\widetilde{c}_{\ell,i} + \widetilde{c}_{\alpha,i} = C_i$ such that $A(\widetilde{c}_{\alpha,i}) -\lambda L(r_i^*, \widetilde{c}_{\ell,i}) > A(c_{\alpha,i}^*) - \lambda L(r_i^*,c_{\ell,i}^*)$. 
 
 Under this deviation, Provider $i$ offers strictly higher utility than its rival at the original request load $r_i^*$. Since the user-utility difference between the providers is strictly decreasing in Provider $i$'s request load,  the new user equilibrium assigns Provider $i$ strictly greater demand. Because $p_i>0$ and its expenditure $C_i$ remains unchanged, this deviation strictly increases Provider $i$'s profit, contradicting the PNE. Therefore, at any PNE where both providers receive positive demand,  $c_{\ell,i}^*
=c_{\ell,i}^{\mathrm{opt}}(r_i^*)$ and $c_{\alpha,i}^* =c_{\alpha,i}^{\mathrm{opt}}(r_i^*)$, as defined in Lemma~\ref{lemma:asymmetric_distortion}.

Next, we show that Provider 1 serves more than $M/2$ requests at any PNE when $C_1>C_2$ and $p_1=p_2=p>0$. Suppose for contradiction that $r_1^*\leq M/2$. Provider 1 could deviate to $\widetilde c_{\ell,1}=c_{\ell,2}^*$ and $\widetilde c_{\alpha,1}=C_1-c_{\ell,2}^*$. This allocation is feasible since $C_1>C_2$ and $c_{\ell,2}^*\leq C_2$. Moreover, $\widetilde c_{\alpha,1} > C_2-c_{\ell,2}^* = c_{\alpha,2}^*$.  By strict monotonicity of $A$, Provider 1
offers strictly higher utility than Provider 2 when both serve $M/2$ requests, since their inference allocations and prices are equal. Thus, the new user equilibrium assigns Provider 1 strictly more than $M/2$ requests. Since expenditure remains fixed at $C_1$, this deviation strictly increases its profit, contradicting the PNE. Therefore, $r_1^*>M/2$.

Finally, consider the symmetric baseline with budgets $(C_1, C_1)$ and equal prices $p$. By Proposition~\ref{prop:baseline_equal_split}, a symmetric PNE exists and each provider serves $M/2$ requests. The same argument gives $c_\ell^{\mathrm{sym}}
=c_{\ell,1}^{\mathrm{opt}}(M/2)$ and $c_\alpha^{\mathrm{sym}}
=c_{\alpha,1}^{\mathrm{opt}}(M/2)$.

In the asymmetric PNE, both providers receive positive demand by assumption, and Provider 1 serves $r_1^*>M/2$. Hence, $c_{\ell,1}^* =c_{\ell,1}^{\mathrm{opt}}(r_1^*)$ and $c_{\alpha,1}^* =c_{\alpha,1}^{\mathrm{opt}}(r_1^*)$.

Since Provider 1 has the same budget $C_1$ in both the symmetric and asymmetric settings, 
applying Lemma~\ref{lemma:asymmetric_distortion} yields $c_{\ell,1}^* \ge c_\ell^{\mathrm{sym}}$ and $c_{\alpha,1}^* \le c_\alpha^{\mathrm{sym}}$, where the inequalities are strict when Provider 1 allocates strictly positive compute to both accuracy and latency in both equilibria.
\end{proof}

\subsection{User Utility with Asymmetric Compute}
\label{appx:subsec:user_utility_degradation}

\begin{proof}[Proof of Theorem \ref{thm:asymmetric_user_utility}]
Fix $0 < \delta < C_{\mathrm{avg}}$. Let $f_{\mathrm{sym}} := f(s_{\mathrm{sym}}^*)$  and $f_\delta := f(s_{\delta}^*;r_i^*)$ denote equilibrium user utility in the symmetric and asymmetric games, respectively. By symmetry, $f_{\mathrm{sym}} = f_i ( s_{i, \mathrm{sym}}^* ; M/2) $ for either provider $i$. Since both providers receive positive demand under $s_{\delta}^*$, the user-equilibrium condition implies $f_\delta = f_i(s_{i, \delta}^*; r_i^*(s_\delta)^*)$ for either $i \in \{1, 2\}$.

\paragraph{Optimality of the symmetric baseline.}
We first show $(c_\ell^{\mathrm{sym}},c_\alpha^{\mathrm{sym}})$ maximizes user utility at request load $M/2$, subject to budget $C_{\mathrm{avg}}$. 
Suppose there exists an allocation $(c_\ell', c_\alpha')$ satisfying $c_\ell' + c_\alpha' = C_{\mathrm{avg}}$ such that $A(c_\alpha')-\lambda L(M/2,c_\ell') > A(c_\alpha^{\mathrm{sym}}) - \lambda L(M/2,c_\ell^{\mathrm{sym}})$. 
If one provider deviates to this allocation while its rival retains the symmetric allocation, it offers strictly higher user utility at request load $M/2$. Since the user-utility difference is strictly decreasing in the deviating provider's request load, the deviation attracts strictly more than $M/2$ requests. Because total compute expenditure remains $C_{\mathrm{avg}}$ and $p>0$, this deviation strictly increases the provider's profit, contradicting the symmetric PNE. Therefore, 
\begin{equation}
\label{eq:symmetric_baseline_utility_optimality}
    f_{\mathrm{sym}}
    = \max_{\substack{c_\ell,c_\alpha\geq 0\\
    c_\ell+c_\alpha= C_{\mathrm{avg}}}}
    \left\{
    A(c_\alpha)-\lambda L(M/2,c_\ell)
    \right\}-p.
\end{equation}

\paragraph{Comparison with asymmetric equilibrium.} Consider any PNE of the asymmetric game where both providers receive positive demand. By Definition~\ref{def:indif_condition} and equal prices, both providers offer the same utility. Hence,
\begin{align*}
f_\delta &=\frac12\sum_{i=1}^2
\bigl[ A(c_{\alpha,i}^*) -\lambda L(r_i^*,c_{\ell,i}^*)-p \bigr].
\end{align*}

Using concavity of $A$ and joint convexity of $L$, Jensen's inequality gives
\begin{align}
f_\delta
&\le A\left( \frac{c_{\alpha,1}^*+c_{\alpha,2}^*}{2}
\right) -\lambda L\left( \frac{r_1^*+r_2^*}{2}, \frac{c_{\ell,1}^*+c_{\ell,2}^*}{2}\right) - p \nonumber\\
&=
A\left( \frac{c_{\alpha,1}^*+c_{\alpha,2}^*}{2} \right)
-\lambda L\left( \frac{M}{2}, \frac{c_{\ell,1}^*+c_{\ell,2}^*}{2} \right)-p \label{eq:asymmetric_user_utility_jensen_6}\\
&\le f_{\mathrm{sym}}
\label{eq:asymmetric_user_utility_jensen_7}
\end{align}

The final inequality follows from Equation~\eqref{eq:symmetric_baseline_utility_optimality}, since the averaged allocation 
$\frac12\sum_{i=1}^2 (c_{\ell,i}^*+c_{\alpha,i}^*) = \frac{C_1+C_2}{2} = C_{\mathrm{avg}}$ exhausts budget $C_{\mathrm{avg}}$.

We now show that the inequality is strict. If $c_{\alpha,1}^*\neq c_{\alpha,2}^*$, strict concavity of $A$ makes the first inequality in Equation~\eqref{eq:asymmetric_user_utility_jensen_6} strict. Otherwise, $c_{\alpha,1}^*=c_{\alpha,2}^*$. Since both providers receive positive demand
and charge the same price, user indifference implies $L(r_1^*,c_{\ell,1}^*) = L(r_2^*,c_{\ell,2}^*)$. Because $C_1\neq C_2$ and both providers exhaust their budgets, equal accuracy allocations imply $c_{\ell,1}^*\neq c_{\ell,2}^*$. Thus, $(r_1^*,c_{\ell,1}^*) \neq (r_2^*,c_{\ell,2}^*)$. Since $r_1^*,r_2^*>0$, the additional strictness condition on $L$ gives
\begin{align*}
L\left( \frac{M}{2}, \frac{c_{\ell,1}^*+c_{\ell,2}^*}{2} \right) <
\frac{L(r_1^*,c_{\ell,1}^*) + L(r_2^*,c_{\ell,2}^*)}{2}.
\end{align*}

The Jensen inequality is therefore strict, yielding $f_\delta<f_{\mathrm{sym}}$. Thus, $f_\delta<f_{\mathrm{sym}}$ whenever both providers receive positive demand. 
\end{proof}

\section{Simulations}\label{appx:simulations}

We provide additional empirical motivation and robustness checks for the functions mapping compute investments to accuracy and latency. Section~\ref{appx:latency_functional_form} fits a curve to inference latency measurements to motivate the stylized latency function used in Section~\ref{sec:simulations}, and Section~\ref{appx:subsec:latency_and_accuracy_dependencies} then relaxes the assumption that accuracy and latency are independent functions.

\subsection{Latency Functional Form}\label{appx:latency_functional_form}

\begin{figure}[!htbp]
\centering

\begin{minipage}[t]{0.56\textwidth}
\vspace{0pt}
\centering
\resizebox{\linewidth}{!}{%
\begin{tabular}{|l|l|l|l|l|}
\hline
 Batch size & Utilization & Tokens/sec & KV-cache & Tokens/sec/user \\
 (Requests) & (MFU) & (Throughput) & memory & (1/Latency) \\
 \hline
     1      & 0.00 &    212     &      0.1GB      &       212       \\
     2      & 0.01 &    423     &      0.1GB      &       212       \\
     4      & 0.01 &    840     &      0.2GB      &       210       \\
     8      & 0.03 &    1657    &      0.4GB      &       207       \\
     16     & 0.05 &    3221    &      0.8GB      &       201       \\
     32     & 0.10 &    6099    &      1.7GB      &       191       \\
     64     & 0.18 &   11024    &      3.4GB      &       172       \\
    128     & 0.31 &   18489    &      6.7GB      &       144       \\
    256     & 0.47 &   27953    &     13.4GB      &       109       \\
    512     & 0.63 &   37568    &     26.8GB      &       73        \\
    1024    & 0.76 &   45370    &     53.7GB      &       44        \\
    2048    & 0.84 &   50627    &     107.4GB     &       25        \\
    4096    & 0.90 &   53741    &     214.7GB     &       13        \\
    8192    & 0.92 &   55446    &     429.5GB     &        7        \\
   16384    & 0.94 &   56340    &     859.0GB     &        3        \\
\hline
\end{tabular}}
\vspace{0.45cm}
\captionof{table}{\textbf{Data for fitting latency curve.} Performance characteristics of a B200 GPU with NVSwitch interconnect across batch sizes, used to fit the latency curves in Figure~\ref{fig:curve_fits}.}
\label{table:requests_data}
\end{minipage}
\hfill
\begin{minipage}[t]{0.42\textwidth}
\vspace{0pt}
\centering
\includegraphics[width=\linewidth]{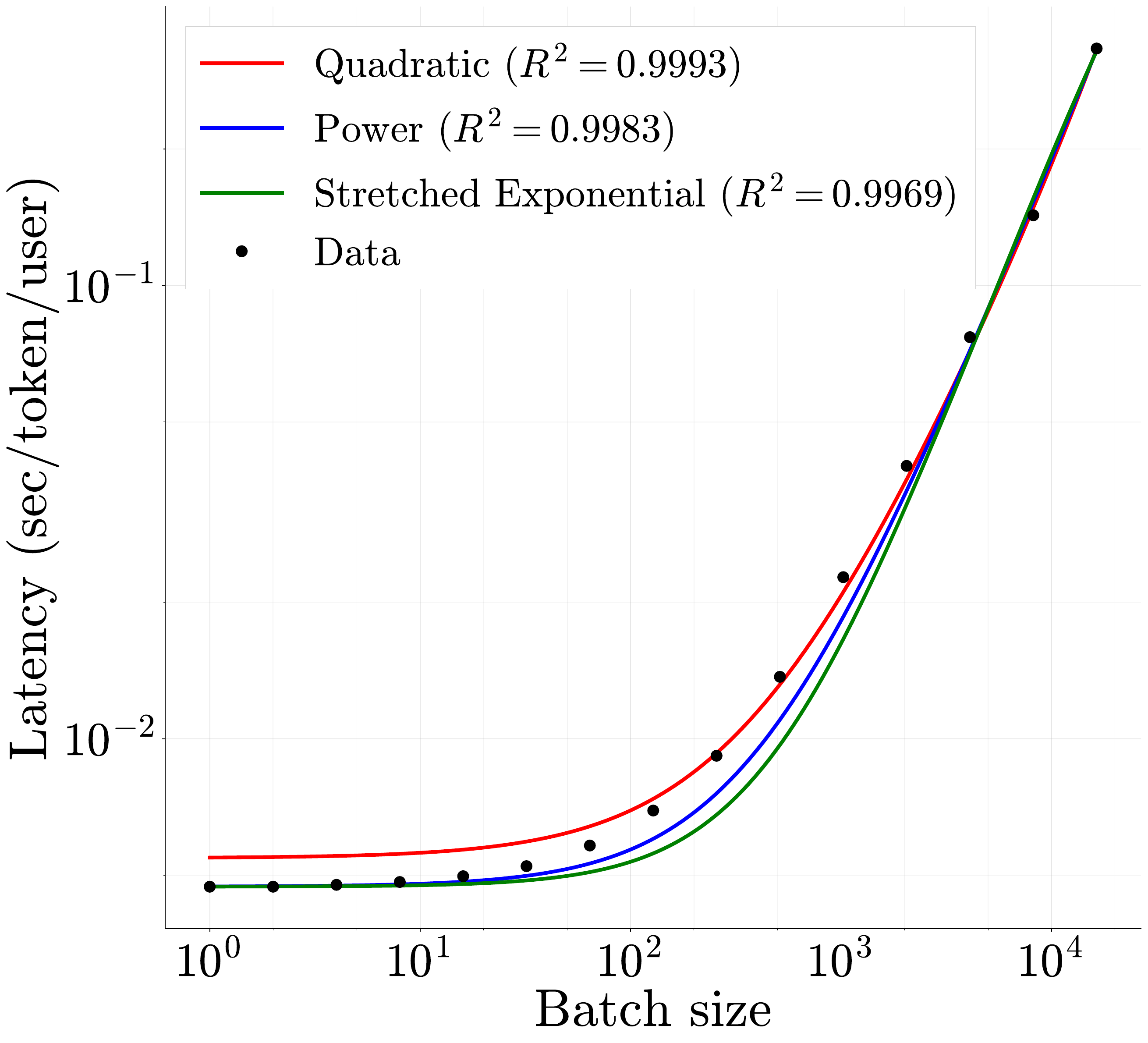}
\captionof{figure}{\textbf{Comparison of curve fits for latency (log-log scale).}
Quadratic, power-law, and stretched-exponential fits for per-token latency as a function of batch size.}
\label{fig:curve_fits}
\end{minipage}

\end{figure}

We fit a quadratic curve to the relationship between batch size and per-token latency using the measurements in Table~\ref{table:requests_data}, where batch size is a proxy for concurrent serving load, not a direct measurement of requests per second. The resulting fit is $L(r)=3.06\times10^{-10}r^2+1.5\times10^{-5}r+0.005452$, shown in Figure~\ref{fig:curve_fits}.

\subsection{Latency and Accuracy Dependencies} \label{appx:subsec:latency_and_accuracy_dependencies} 

Our theoretical results assume that accuracy and latency depend independently on training and inference compute, as when providers expand serving capacity without changing the underlying model or per-request compute. However, larger or more compute-intensive reasoning models can improve accuracy at the expense of inference latency, while compression and early-exit techniques can reduce latency at the expense of output quality~\cite{miao2024,yang2025}.

To capture this dependence, we introduce a training-dependent factor into the baseline latency function.
\begin{equation}\label{eq:coupled_latency}
L(r_i, c_{\ell, i}, c_{\alpha, i}) = \frac{r_i^2}{1 + c_{\ell, i}} \left[ 1 + \kappa \; \Bigl( \frac{c_{\alpha, i}}{C_{\mathrm{ref}}} \Bigr)^{1/2} \right].
\end{equation}

Here, $C_{\mathrm{ref}}$ is a reference training-compute budget and $\kappa \ge 0$ controls the strength of coupling. Setting $\kappa=0$ recovers the independent latency function in Equation~\eqref{eq:latency_func} with $b=1$. The square-root dependence is motivated by Chinchilla-style scaling~\cite{hoffmann2022}, under which model size grows approximately with the square root of training compute. 

\paragraph{Simulation results.} We repeat the simulations in Section~\ref{sec:simulations}, varying the coupling strength $\kappa \in \{0, 0.5, 1, 1.5, 2\}$ with $C_{\mathrm{ref}}=5000$. All other parameters match Section~\ref{subsec:simulation_results} ($\lambda = 0.001$, $q = 0.1$, $p_1 = p_2 = 40$), and we fix $M = 1000$ unless stated otherwise. Equilibria are computed and verified using the same best-response procedure.


\begin{figure}[!ht]
\includegraphics[width=\linewidth]{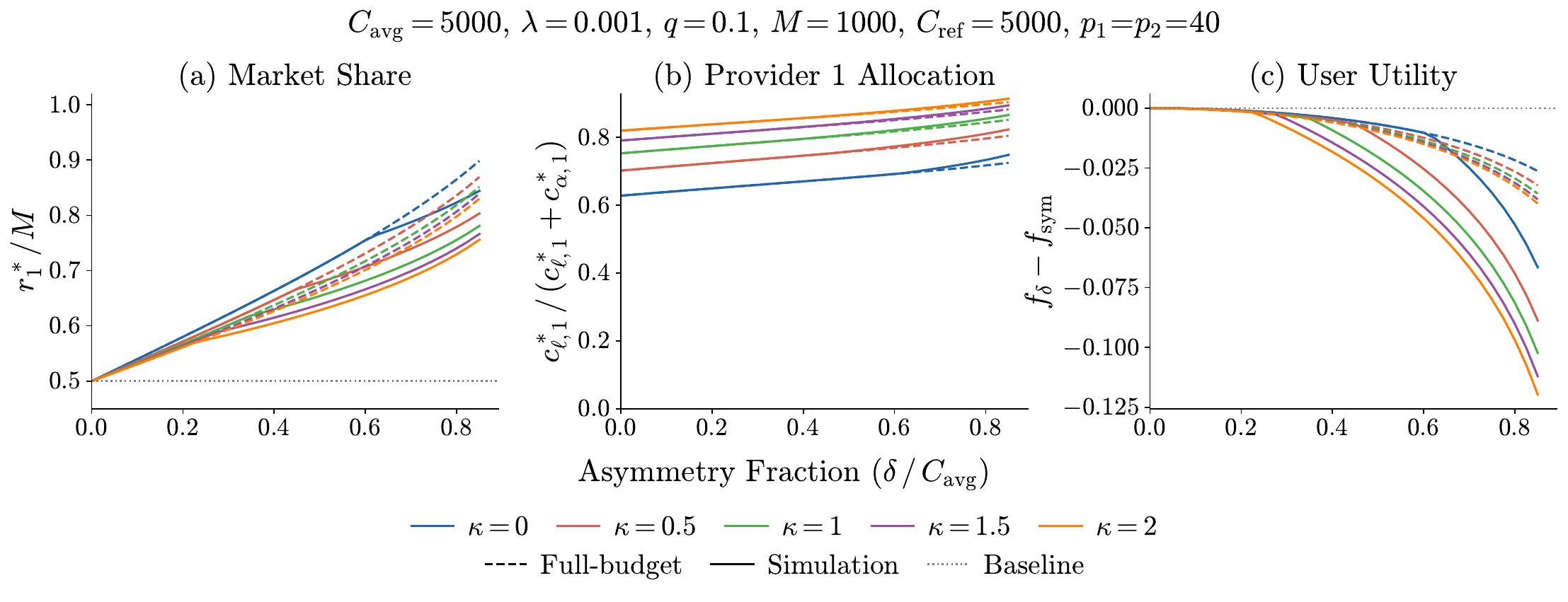}
\caption{\textbf{Equilibrium effects of compute asymmetry under fixed aggregate compute.} Replication of Figure \ref{fig:simulations_varying_delta} using the coupled latency function in Equation~\eqref{eq:coupled_latency}. }
\label{fig:coupled_varying_delta}
\end{figure}

\paragraph{Effects of compute asymmetry under coupled latency.} Figure~\ref{fig:coupled_varying_delta}  shows that compute asymmetry still increases the higher-budget provider's market share and inference-compute share while reducing equilibrium user utility relative to the symmetric baseline. Stronger coupling reduces the higher-budget provider's market share and increases its inference-compute share, because  training larger models makes inference capacity more valuable.

This added latency cost is particularly consequential for the higher-budget provider, limiting its ability to attract users through accuracy improvements. Coupling also increases the welfare loss from compute asymmetry, as concentrating compute in the higher-budget provider raises model accuracy but increases latency for the majority of requests.

\begin{figure}[!ht]
\includegraphics[width=\linewidth]{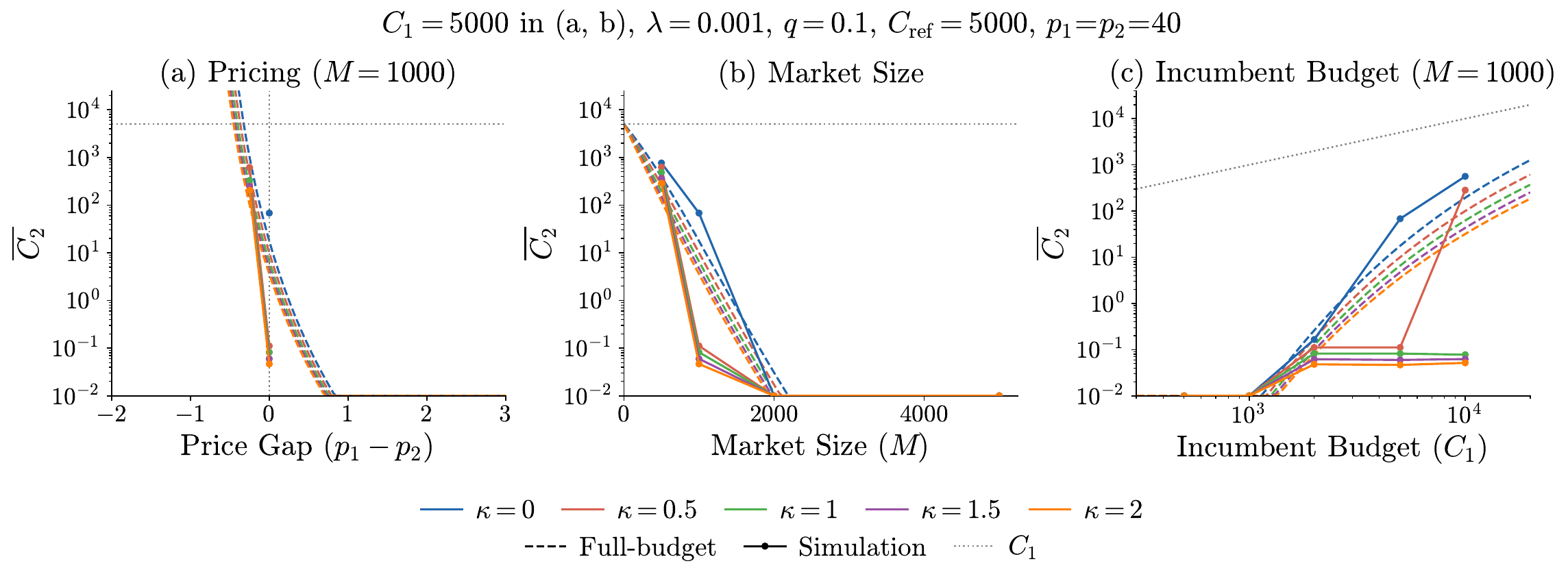}
\caption{\textbf{Parameters affecting the compute threshold for entry.}  Replication of Figure \ref{fig:entry_threshold} using the coupled latency function in Equation~\eqref{eq:coupled_latency}. Coupling weakly lowers the threshold.}
\label{fig:coupled_entry_threshold}
\end{figure}

\paragraph{Compute threshold for entry.} Figure~\ref{fig:coupled_entry_threshold} shows that stronger coupling weakly lowers the entrant's compute threshold by increasing the incumbent's cost of serving the entire market. The qualitative dependence of the threshold on prices, market size, and the incumbent's budget is unchanged. Unlike Figure~\ref{fig:entry_threshold}(c), panel (c) fixes market size and varies the incumbent's budget to isolate how coupling affects entry barriers.

\begin{figure}[!ht]
\includegraphics[width=\linewidth]{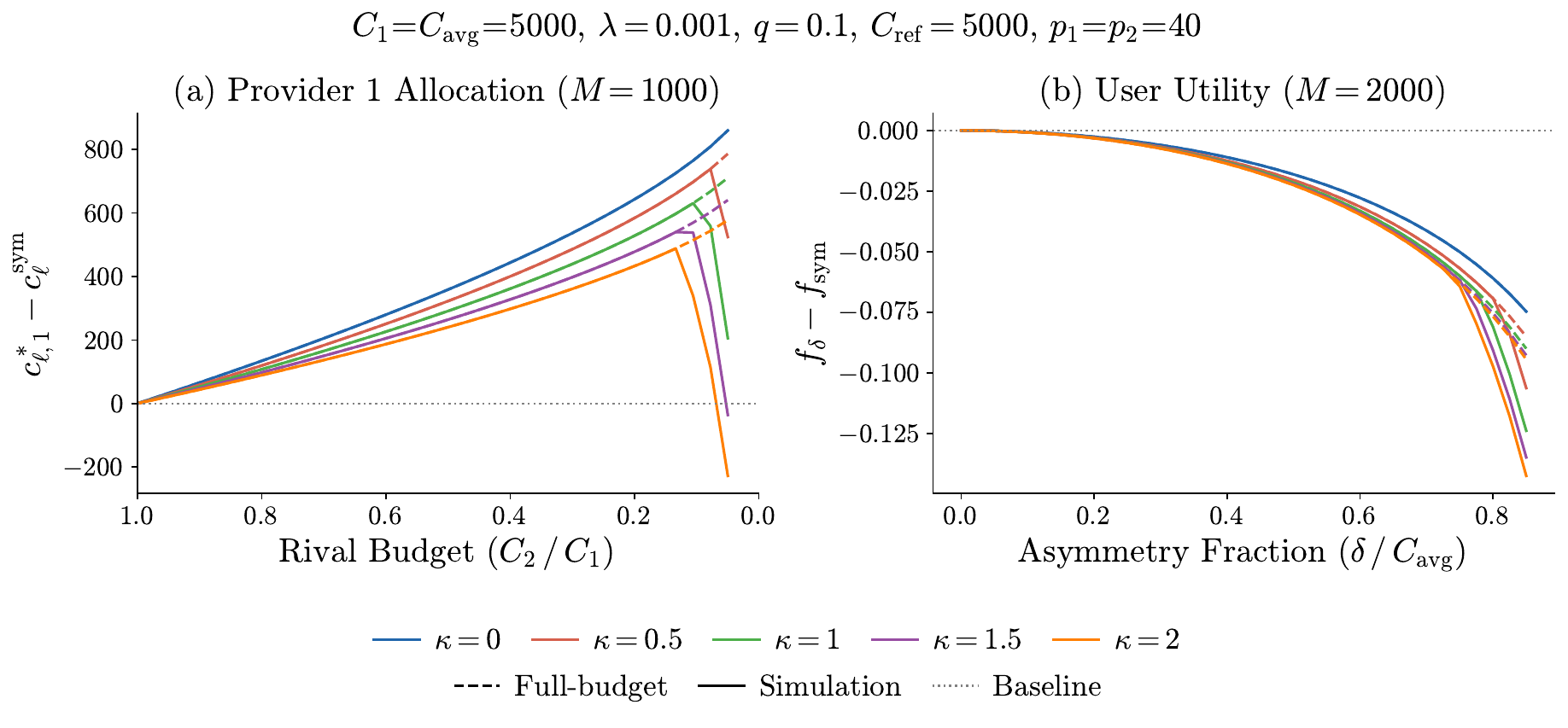}
\caption{\textbf{Sensitivity of the theoretical results to model assumptions.}  Replication of Figure \ref{fig:assumption_limits} using the coupled latency function in Equation~\eqref{eq:coupled_latency}.}
\label{fig:coupled_assumption_limits}
\end{figure}

\paragraph{Sensitivity of the allocation and welfare results.} In Figure~\ref{fig:coupled_assumption_limits}, the higher-budget provider generally increases its inference investment relative to the symmetric baseline. The absolute shift $c^*_{\ell,1} - c^{\mathrm{sym}}_\ell$ becomes smaller under stronger coupling because coupling also raises inference investment in the symmetric setting. This shift can reverse when the higher-budget provider approaches full market share, as attracting additional users has little benefit. Compute asymmetry also reduces user utility across all tested coupling strengths.

\end{document}